\documentclass[aps,reprint,amsmath,amssymb, pra,superscriptaddress]{revtex4-2}

\usepackage{graphicx}
\usepackage{bm}
\usepackage{xcolor}
\usepackage{tikz}
\usetikzlibrary{quantikz}
\usepackage{hyperref}
\usepackage{physics}
\usepackage{multirow}

\definecolor{orange}{HTML}{C65D00}

\begin{document}

\author{Yiding (Daniel) Zhang}
\email{yiding.zhang@physics.ox.ac.uk}
\affiliation{Department of Physics, Yale University, New Haven, CT, USA}

\author{Yunzhe Zheng}
\email{yunzhe.zheng@yale.edu}
\affiliation{Department of Applied Physics and Yale Quantum Institute, Yale University, New Haven, CT 06520, USA}

\author{Aleksander Kubica}
\affiliation{Department of Applied Physics and Yale Quantum Institute, Yale University, New Haven, CT 06520, USA}

  \title{Distilling magic states with a two-qubit stabilizer code}

\begin{abstract}
Magic state distillation (MSD) is a key ingredient of fault-tolerant quantum computation. A natural question is to identify the smallest MSD protocol. For protocols based on qubit stabilizer codes, the smallest known protocol so far uses a $[\![3, 1, 1]\!]$ code. Here, we introduce a smaller MSD protocol that uses a $[\![2, 1, 1]\!]$ repetition code and show it is the unique MSD protocol based on two-qubit stabilizer codes. 
We characterize its distillation performance and show that certain noisy inputs can be distilled into the non-stabilizer target state $\cos(\theta_\star/2)|0\rangle+\sin(\theta_\star/2)|1\rangle$, with $\theta_\star\approx0.996$. 
We further show that adding the rotation associated with this state to Clifford+$T$ reduces gate synthesis costs. Numerically, single-qubit synthesis requires fewer non-Clifford gates on average at the same accuracy. 
Finally, we study its logical-level distillation performance using the $[\![7, 1, 3]\!]$ Steane code under circuit-level noise. 
\end{abstract}

\maketitle

\section{Introduction}

Reliable quantum computation requires quantum error-correcting codes to protect fragile quantum information throughout computation~\cite{PhysRevA.52.R2493,548464,SteaneQEC,PreskillReliable}.
Encoding information in logical qubits provides protection from errors, but it also makes manipulating quantum information harder. Logical Clifford gates are relatively straightforward in many codes, where they often admit transversal implementations that limit the spread of errors~\cite{Gottesman1998}. However, Clifford gates alone cannot support universal quantum computation, which requires access to non-Clifford gates~\cite{AaronsonGottesman2004,BravyiKitaev2005}. Unfortunately, a quantum error-correcting code cannot implement a non-Clifford gate transversally when the full Clifford group can be implemented transversally~\cite{ZengCrossChuang2011,EastinKnill2009}. Therefore, we need alternative protocols to achieve universal quantum computation on the logical level. 

Magic state distillation (MSD) provides a solution to universal quantum computation~\cite{Knill2004,BravyiKitaev2005,Reichardt2005}. MSD prepares multiple noisy resource states and distills them into fewer states with higher fidelity. The distilled target states, often called magic states, can then be consumed to implement non-Clifford gates through magic gate teleportation~\cite{GottesmanChuang1999,BravyiKitaev2005,ZhengZangKubica2026}. Therefore, universal quantum computation is possible with only Clifford operations and noisy resource states.

Since distillation consumes multiple copies of resource states, a natural question is how few input qubits suffice for a single round of distillation. Since the inception of MSD, it has been known that a five-to-one protocol using the $[\![5,1,3]\!]$ code can distill magic states~\cite{BravyiKitaev2005}. Later, it was shown that a three-to-one protocol using a $[\![3,1,1]\!]$ code can distill magic states~\cite{HowardDawkins2016}. Even though two-to-one MSD protocols are known for qutrits~\cite{AnwarCampbellBrowne2012} and for qubits in a setting that allows additional non-Clifford gates during distillation~\cite{LeitchOuyang2026}, it remains unclear whether a two-qubit MSD protocol based on a qubit stabilizer code exists. So far, the smallest MSD protocol based on a qubit stabilizer code used the $[\![3,1,1]\!]$ code proposed in~\cite{HowardDawkins2016}. 

In this work, we introduce a two-to-one MSD protocol using a $[\![2,1,1]\!]$ repetition code with stabilizer generator $ZZ$. For a restricted family of noisy inputs, repeated distillation converges to the pure magic state $\lvert\psi_\star\rangle=\cos(\theta_\star/2)\lvert0\rangle+\sin(\theta_\star/2)\lvert1\rangle$, where $\theta_\star=\arccos z_\star\approx0.996$ and $z_\star$ is the unique real root of $z^3+z^2+z-1=0$. We also show that general noisy input states can permit partial distillation, where the fidelity can be improved within a finite number of rounds. Up to Clifford equivalence, the protocol is the unique MSD protocol based on a two-qubit stabilizer code. We also demonstrate the value of exotic magic states for gate synthesis. Numerically, adding the rotation $R_y(\theta_\star)=\mathrm{exp}(-i\theta_\star Y/2)$ to the Clifford+$T$ gate set reduces the average number of non-Clifford gates to approximate single-qubit gates at a given accuracy.  
Finally, we study the protocol's logical-level performance under circuit-level noise encoded in the $[\![7,1,3]\!]$ Steane code. We show that the leading error contribution is from two-qubit gates. 

\section{Stabilizer reductions and distillation} 
\label{sec:preliminaries}

In this section, we review the concept of stabilizer reduction~\cite{CampbellBrowne2009,ZhengLiu2025}. Then, we use it to define distillation and partial distillation. 

Stabilizer reduction provides a common framework for analyzing magic state distillation. In this framework, an MSD protocol is specified by a stabilizer code with a specific logical basis. The protocol begins with noisy resource states that are projected onto the codespace, and the logical qubits are decoded to produce the output.
Here, we focus on $[\![n, 1]\!]$ stabilizer codes performing $n$-to-1 protocols with identical noisy single-qubit inputs $\rho$. 

Let $\{S_1, \ldots, S_{n-1} \}$ be the independent stabilizer generators, the codespace projector is
\begin{equation}
    P = \prod_{i=1}^{n-1} \frac{I+S_i}{2}.
\end{equation}
Measuring the stabilizer generators and post-selecting on the all $+1$ outcome gives the normalized state
\begin{equation}
    \rho_{\mathrm{post}}=
    \frac{P\rho^{\otimes n}P}{\operatorname{Tr}\!\left[P\rho^{\otimes n}\right]},
    \label{eq:post-measurement-state}
\end{equation}
which lies in the codespace. Therefore, decoding with the Clifford unitary $D$ associated with the code~\cite{Gottesman1997,BravyiKitaev2005} gives a single-qubit state in tensor product with a stabilizer state $\ket{s}$,
\begin{equation}
    D\rho_{\mathrm{post}}D^\dagger
    =\mathcal R(\rho)\otimes\ketbra{s}{s}.
\end{equation}
Tracing out the ancillas gives the normalized single-qubit output state

\begin{equation}
    \mathcal{R}(\rho)=
    \frac{\operatorname{Tr}_{\mathrm{anc}}\!\left[D P\rho^{\otimes n}P D^\dagger\right]}
    {\operatorname{Tr}\!\left[P\rho^{\otimes n}\right]},
    \label{eq:stabilizer-reduction}
\end{equation}
where the acceptance probability $\mathrm{Tr}[ P \rho^{\otimes n}]$ needs to be nonzero. 

In practice, we can choose a decoding unitary to satisfy $DPD^\dagger = I \otimes (|0\rangle \! \langle 0|)^{\otimes n-1}$. We apply the decoding unitary to the input state, then measure in the computational basis and post-select on the all $+1$ outcome. This rearrangement avoids the need for extra ancilla qubits to measure the stabilizer generators. 

We now consider repeated application of the stabilizer reduction defined above. Each subsequent round consumes $n$ independent copies of the previous round's output, giving
\begin{equation}
    \rho_{k+1}=\mathcal R(\rho_k) , \qquad k \geq 0 .
\end{equation}

Since any single-qubit state can be written as a vector within the Bloch sphere
\begin{equation}
    \rho(\mathbf r)=\frac{1}{2}(I+xX+yY+zZ),
    \qquad \mathbf r=(x,y,z),
\end{equation}
the recursive protocol defines a nonlinear dynamical system within the Bloch sphere~\cite{ZhengLiu2025}
\begin{equation}
    \mathbf r_{k+1}=\Phi(\mathbf r_k),
    \label{eq:dynamical-system}
\end{equation}
where $\Phi=(\Phi_x,\Phi_y,\Phi_z)$ is the Bloch-vector map associated with a single round of stabilizer reduction, and $\Phi_x$, $\Phi_y$, and $\Phi_z$ are all rational functions 
of the input Bloch coordinates $(x,y,z)$, where the polynomial coefficients are integer. The target state $\rho_\star = \rho(\bm r_\star)$ in the stabilizer reduction protocol corresponds to a fixed point of $\Phi$ satisfying $\Phi(\mathbf r_\star)=\mathbf r_\star$. 

For a pure non-stabilizer target $\rho_\star=|\psi_\star\rangle \! \langle\psi_\star|$, we characterize stabilizer reduction performance through the fidelity after $k$ rounds, 
\begin{equation}
    F_k=\operatorname{Tr}(\rho_\star\rho_k)
    =\frac{1+\mathbf r_\star\cdot\mathbf r_k}{2}.
    \label{eq:distillation-fidelity}
\end{equation}
For a fixed protocol $\mathcal{R}$, we say that it distills into the pure target state $\rho_\star$ using a mixed non-stabilizer input state $\rho_0$  if $\lim_{k \rightarrow \infty} F_k = 1$. In other words, we say $\rho_0$ is distillable to $\rho_\star$. If at least one such input state exists, $\rho_\star$ is distillable by the protocol, and $\mathcal{R}$ is called a distillation protocol. 

For example, the distillation protocol based on the $[\![15, 1, 3]\!]$ quantum Reed--Muller code can distill into the $\ket{T}=T\ket{+}$ state with Bloch vector $\mathbf r_T=(1,1,0)/\sqrt{2}$, while the distillation protocol based on the $[\![5, 1, 3]\!]$ code can distill into the $\ket{F}$ state with $\mathbf r_F=(1,1,1)/\sqrt{3}$~\cite{BravyiKitaev2005}.
Beyond these standard targets, a $[\![3, 1, 1]\!]$ protocol can distill into an exotic magic state with Bloch vector $\mathbf r_\star=(\sin\theta,0,\cos\theta)$, where $\theta=\arctan\sqrt{(\sqrt{5}-1)/2}$~\cite{HowardDawkins2016}. The three-qubit protocol uses the stabilizer generators $\{XZI, ZXX\}$ and logical Pauli operators $\overline X=IZZ$ and $\overline Z=IIX$~\cite{ZhengLiu2025}.
This three-qubit protocol was the smallest previously known MSD protocol based on a qubit stabilizer code.

For a fixed protocol $\mathcal{R}$, we say that a mixed non-stabilizer input state $\rho_0$ is \emph{partially distillable} toward the target state $\rho_\star$ if $F_k > F_0$ for some finite $k \geq 1$. Both distillation and partial distillation require nonzero acceptance probability at every round.

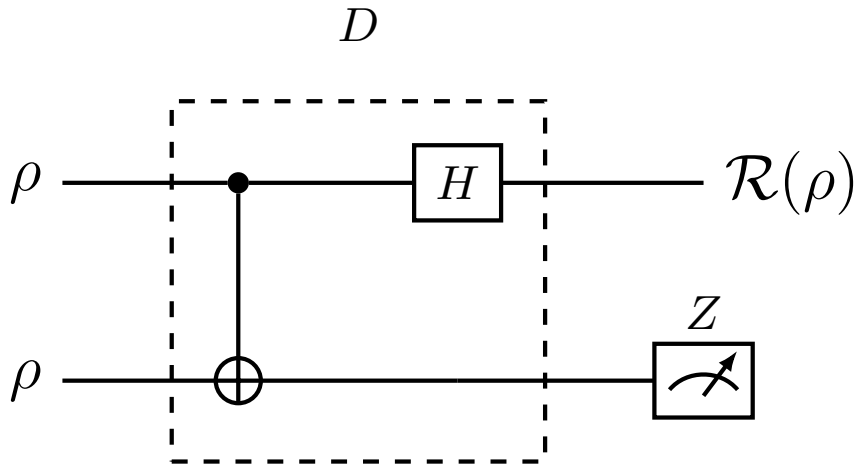
\begin{figure}[t]
    \centering
    \begin{quantikz}[column sep=1cm]
        \lstick{\large $\rho$} & \ctrl{1}\gategroup[wires=2,steps=2,style={dashed,inner sep=5pt},label style={label position=above,anchor=south,yshift=2pt}]{$D$} & \gate{H} & \rstick{\large $\mathcal{R}(\rho)$}\qw \\
        \lstick{\large $\rho$} & \targ{} & \qw & \meter{$Z$}
    \end{quantikz}
    \caption{Stabilizer reduction circuit for the $[\![2, 1, 1]\!]$ stabilizer code described in Eq.~\eqref{eq:2q_example}. The dashed box denotes the decoding unitary. The $Z$-basis measurement is post-selected on the +1 outcome.}
    \label{fig:2MSD}
\end{figure}

\section{Two-qubit stabilizer reduction protocols}
\label{sec:two-qubit}

We now introduce a two-qubit stabilizer code that distills magic states in the stabilizer reduction framework. Then, we show that it is unique, up to Clifford equivalence, among other two-qubit stabilizer codes. 

\subsection{Magic state distillation with a two-qubit repetition code}
\label{sec:repetition}

Consider the two-qubit repetition code with stabilizer generator and logical Pauli operators
\begin{equation}
    S=ZZ,\qquad \overline X=ZI,\qquad \overline Z=XX.
    \label{eq:2q_example}
\end{equation}
The logical $X$ and $Z$ operators are interchanged 
relative to the usual convention. Notably, the choice of logical operators is important because different choice of logical operators may correspond to different stabilizer reduction protocols. Accordingly, the decoding Clifford unitary is $D=H_1\mathrm{CNOT}_{1\to2}$. 
The associated protocol is illustrated in Fig.~\ref{fig:2MSD}.

To understand how the protocol distills noisy inputs into a target magic state, we analyze its associated dynamical system. Substituting the code into Eq.~\eqref{eq:stabilizer-reduction} gives
\begin{equation}
    \Phi(x,y,z)=\left(
        \frac{2z}{1+z^2} \ , \ 
        -\frac{2xy}{1+z^2} \ , \ 
        \frac{x^2-y^2}{1+z^2}
    \right).
    \label{eq:repetition-map}
\end{equation}
Input states on the plane $y=0$ are invariant under $\Phi$ because $\Phi_y(x,0,z) = 0$. Therefore, we consider a fixed point $\mathbf r_\star=(x_\star,0,z_\star)$ on this plane. The condition $\Phi(\mathbf r_\star)=\mathbf r_\star$ reduces to
\begin{equation}
    x_\star=\frac{2z_\star}{1+z_\star^2},\quad
    z_\star=\frac{x_\star^2}{1+z_\star^2}.
    \label{eq:repetition-fixed-point}
\end{equation}

For a pure non-stabilizer fixed point, the requirement of $x^2_\star + z_\star^2=1$ reduces these equations to
\begin{equation}
    z_\star^3+z_\star^2+z_\star-1=0.
\end{equation}
Numerically, $\mathbf r_\star\approx(0.8393,0,0.5437)$.
The corresponding non-stabilizer target state is
\begin{equation}
    \begin{gathered}
        |\psi_\star\rangle=R_y(\theta_\star)|0\rangle,\\
        \theta_\star=\arctan(x_\star/z_\star)\approx0.996,
    \end{gathered}
    \label{eq:repetition-target}
\end{equation}
with $R_y(\theta)=\exp(-i\theta Y/2)$.

\begin{figure}[t]
    \centering
    \includegraphics[width=\linewidth]{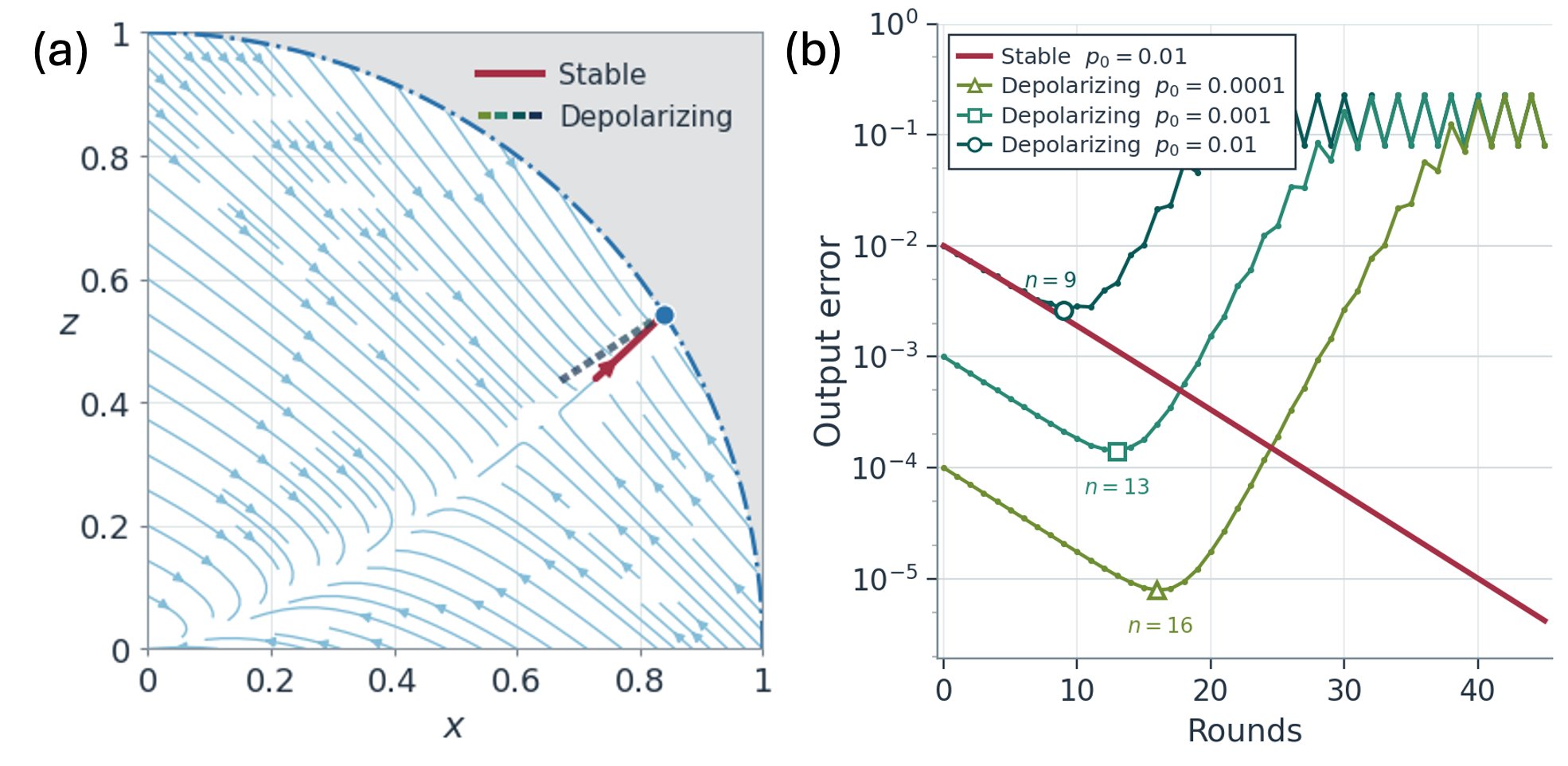}
    \caption{(a) Flow diagram of the two-qubit repetition code's dynamical system in the $x$-$z$ plane ($y=0$). The solid red curve shows the stable manifold near the target. The dashed line shows the direction of depolarizing noise from the target state.
    (b) State error $p_k=1-F_k$ versus distillation round $k$ for an input on the stable manifold (red) and for depolarized inputs. The legend gives the initial error $p_0$. The markers indicate the minimum error for each depolarized input.
    }
    \label{fig:repetition_code}
\end{figure}

Having identified the target state, we now determine which mixed input states converge to it and characterize the fidelity improvement achievable under repeated stabilizer reduction. The Jacobian matrix of Eq.~\eqref{eq:repetition-map} at $\mathbf r_\star$ is
\begin{equation}
    J_\star=
    \begin{pmatrix}
        0&0&x_\star\\
        0&-(1+z_\star^2)&0\\
        1+z_\star^2&0&-x_\star z_\star
    \end{pmatrix},
\end{equation}
with eigenvalues
\begin{equation}
    \lambda_s=x_\star,\qquad
    \lambda_{u,1}=\lambda_{u,2}=-(1+z_\star^2).
\end{equation}
Since $\lambda_s\approx0.8393$ and $|\lambda_{u,1}|=|\lambda_{u,2}|\approx1.2956$, the target is a saddle fixed point with one converging direction and two diverging directions. By the local stable manifold theorem~\cite[Theorem~3.1]{AbbondandoloMajer2006}, there is a one-dimensional local stable manifold through $\mathbf r_\star$ with tangent direction $(1,0,1)$. It admits the local parameterization
\begin{equation}
    \mathbf r(t)=\mathbf r_\star+t(1,0,1)+\mathcal O(t^2) ,
    \label{eq:repetition-stable-manifold}
\end{equation}
where $t<0$ and $|t|\ll 1$. Trajectories on the local stable manifold converge to $\mathbf r_\star$ (See Appendix~\ref{app:repetition-purity}). 

Since the acceptance probability is nonzero at every round, every mixed non-stabilizer input on this local manifold is distillable to $\rho_\star$. This convergence is illustrated in Fig.~\ref{fig:repetition_code}(a), which shows the flow diagram of the dynamical system in Eq.~\eqref{eq:repetition-map} with $y=0$.

We quantify the state error after $k$ rounds by the infidelity $    p_k=1-F_k=\frac{1-\mathbf r_k\cdot\mathbf r_\star}{2}$. 
The red curve in Fig.~\ref{fig:repetition_code}(b) shows an input on the local stable manifold with initial error $p_0=0.01$. Its error decreases over all rounds shown, consistent with asymptotic linear convergence. Near the target, one successful round on this manifold gives
\begin{equation}
    p_{k+1}=\lambda_s p_k+\mathcal O(p_k^2),
    \qquad \lambda_s=x_\star\approx0.8393.
    \label{eq:repetition-linear-convergence}
\end{equation}

Next, we consider input states that do not lie on the stable manifold. As a concrete example, we prepare the initial inputs by applying depolarizing noise to the target,
\begin{equation}
    \rho(s)=(1-s)\rho_\star+sI/2,
    \qquad 0\leq s\leq1.
    \label{eq:repetition-noise}
\end{equation}
For such an initial state $\rho(s)$, the error is $p_0=s/2$. For the three depolarized inputs in Fig.~\ref{fig:repetition_code}(b), the error initially drops, reaches a minimum, and then increases. The zigzag in the output error arises because even and odd rounds approach $\ket{0}$ and $\ket{+}$, respectively, and these states have different fidelities with $\rho_\star$. These inputs exhibit only partial distillation toward $\rho_\star$ by gaining fidelity over a finite number of rounds without converging to the target. Smaller $p_0$ extends the partial distillation interval and lowers the minimum output error. For weak depolarizing noise, the first round also gives $p_1=x_\star p_0+\mathcal O(p_0^2)$.

To characterize single-round error suppression, we substitute the depolarized input into Eq.~\eqref{eq:repetition-map}. The change in state error is
\begin{equation}
    p_1-p_0
    =\frac{s(1-s)z_\star^2(s-x_\star^2)}{2[1+(1-s)^2z_\star^2]},
    \label{eq:repetition-threshold}
\end{equation}
where we used the fact that $x^2_\star+z^2_\star=1$.
The nontrivial crossing $p_1=p_0$ occurs at $s=x_\star^2\approx0.704$, or $p_0=x_\star^2/2\approx0.352$. One round increases fidelity for $0<p_0<x_\star^2/2$. The depolarized input is a mixed non-stabilizer state for $0<s<1-1/(x_\star+z_\star)$. The upper limit corresponds to an initial state error of approximately $0.1385$.

\subsection{Uniqueness of two-qubit magic state distillation}
\label{sec:generalization}

Among fixed two-to-one stabilizer reductions acting on identical inputs, the protocol in Sec.~\ref{sec:repetition} is the only one, up to Clifford equivalence, that distills a mixed non-stabilizer state into a pure magic state.

\begin{figure}[t]
    \centering
    \begin{quantikz}[column sep=1cm]
        \lstick{\large $\rho$} & \gate{U^\dagger}\gategroup[wires=2,steps=3,style={dashed,inner sep=5pt},label style={label position=above,anchor=south,yshift=2pt}]{$D'$} & \gate[wires=2]{D} & \gate{U} & \rstick{\large $\mathcal R'(\rho)$}\qw \\
        \lstick{\large $\rho$} & \gate{U^\dagger} & & \qw & \meter{$Z$}
    \end{quantikz}
    \caption{Circuit illustration of Clifford equivalence. Applying a single-qubit Clifford $U$ to the output and $U^\dagger$ to each input yields the Clifford-equivalent protocol in Eq.~\eqref{eq:two-qubit-clifford-conjugacy}. }
    \label{fig:clifford-equivalence}
\end{figure}
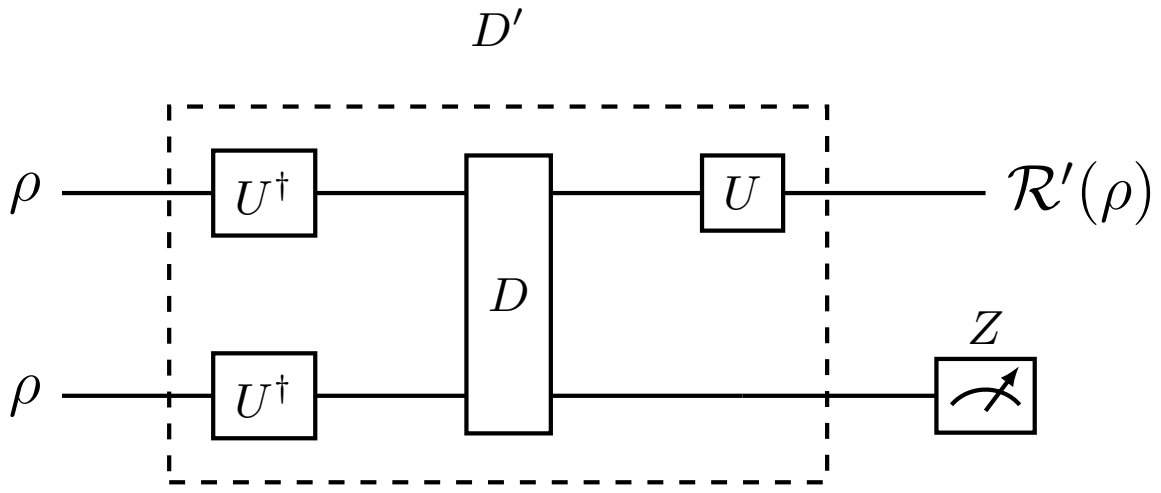

Two stabilizer reduction protocols $\mathcal R$ and $\mathcal R'$ are Clifford equivalent if, for some single-qubit Clifford $U$, the circuit for $\mathcal R'$ is obtained by applying $U^\dagger$ to both inputs of $\mathcal R$ and $U$ on its output, as shown in Fig.~\ref{fig:clifford-equivalence}.
If $D$ and $D^\prime$ are the decoding unitaries for $\mathcal{R}$ and $\mathcal{R}^\prime$, respectively, then 
\begin{equation}
    D'=(U\otimes I)D(U^\dagger\otimes U^\dagger) , 
    \label{eq:two-qubit-clifford-conjugacy}
\end{equation}
and $\mathcal R'(\rho)=U\mathcal R(U^\dagger\rho U)U^\dagger$. If $\mathcal R$ distills a mixed input $\rho_0$ into $\rho_\star$, then the Clifford-equivalent protocol $\mathcal R'$ distills $U\rho_0U^\dagger$ into $U\rho_\star U^\dagger$. In this scenario, we treat $\mathcal R$ and $\mathcal R'$ as the same protocol.

Let $(S,\overline X,\overline Z)$ and $(S',\overline X',\overline Z')$ specify the two stabilizer codes associated with protocols $\mathcal{R}$ and $\mathcal{R}'$. For $P\in\{X,Z\}$, the circuit relation in Eq.~\eqref{eq:two-qubit-clifford-conjugacy} gives
\begin{equation}
    \begin{aligned}
        S'&=(U\otimes U)S(U^\dagger\otimes U^\dagger),\\
        \overline P'&=(U\otimes U)\,\overline{U^\dagger P U}\,(U^\dagger\otimes U^\dagger).
    \end{aligned}
    \label{eq:two-qubit-clifford-stabilizers}
\end{equation}
Since $U$ is a Clifford, $U^\dagger P U$ is a Pauli operator;
the bar denotes its corresponding logical operator, with $\overline Y=i\overline X\overline Z$. For example, choosing $U=H$ for the protocol in Sec.~\ref{sec:repetition}, Eq.~\eqref{eq:two-qubit-clifford-stabilizers} gives
\begin{equation}
    S'=XX,\qquad \overline X'=ZZ,\qquad \overline Z'=XI.
    \label{eq:repetition-clifford-example}
\end{equation}
This equivalent protocol distills to $H\rho_\star H$, whose Bloch vector is $(z_\star,0,x_\star)$.

Next, consider general two-qubit stabilizer reduction protocols. We restrict our attention to weight-two generators, since weight-one generators can only produce a Clifford-rotated input state or a stabilizer state. Every weight-two stabilizer reduction protocol is Clifford-equivalent to a protocol with generator $ZZ$ or $XY$. So, up to Clifford equivalence, we may choose $ZZ$ and $XY$ as representatives of weight-two generators. For either generator, there are three nontrivial logical Pauli operators up to multiplication by the stabilizer and overall phases. We choose the following representatives 
\begin{equation}
    (A,B,C)=
    \begin{cases}
        (IZ,XX,XY),&S=ZZ,\\
        (IY,YX,YZ),&S=XY.
    \end{cases}
    \label{eq:logical_pauli_choices}
\end{equation}
Their Bloch-vector maps are, respectively,
\begin{align}
    (f_A,f_B,f_C) &= \frac{(2z, \ x^2-y^2 , \ 2xy)}{1+z^2}, \nonumber \\
    (g_A,g_B,g_C) &= \frac{(x+y , \ xy+z^2 ,\ z(y-x))}{1+xy}.
\end{align}
There are 24 distinct choices of logical Pauli operators for each stabilizer. Table~\ref{tab:two-qubit-families} summarizes these assignments after reducing additional Clifford-equivalent maps. We examine all possibilities and find that the protocol in Sec.~\ref{sec:repetition} is the unique protocol that can distill magic states, up to Clifford equivalence. The detailed analysis can be found in Appendix~\ref{app:two-qubit-classification}.
\begin{table}[t]
    \centering
    \small
    \setlength{\tabcolsep}{3pt}
    \renewcommand{\arraystretch}{1.12}
    \begin{tabular}{@{}ccccc@{}}
        \hline\hline
        \noalign{\vskip 3pt}
        & & & \multicolumn{2}{c}{\shortstack{Non-trivial fixed point}}\\
        \cline{4-5}
        $S$ & $(\overline X,\overline Z)$ & Bloch-vector map & Exists? & Local stability\\
        \hline
        \multirow{5}{*}{$ZZ$} & $(A,B)$ & $(f_A,-f_C,f_B)$ & Yes & 1D saddle\\
             & $(B,A)$ & $(f_B,f_C,f_A)$ & No & ---\\
             & $(A,C)$ & $(f_A,f_B,f_C)$ & Yes & Unstable\\
             & $(B,C)$ & $(f_B,-f_A,f_C)$ & Yes & Unstable\\
             & $(B,-A)$ & $(f_B,-f_C,-f_A)$ & Yes & Unstable\\
        \hline
        \multirow{8.5}{*}{$XY$} & $(A,B)$ & $(g_A,g_C,g_B)$ & No & ---\\
             & $(B,A)$ & $(g_B,-g_C,g_A)$ & Yes & 2D saddle\\
             & $(A,C)$ & $(g_A,-g_B,g_C)$ & No & ---\\
             & $(C,A)$ & $(g_C,g_B,g_A)$ & Yes & 2D saddle\\
             & $(C,B)$ & $(g_C,-g_A,g_B)$ & Yes & Unstable\\
             & $(-A,B)$ & $(-g_A,-g_C,g_B)$ & Yes & Unstable\\
             & $(A,-B)$ & $(g_A,-g_C,-g_B)$ & No & ---\\
             & $(-A,-C)$ & $(-g_A,-g_B,-g_C)$ & Yes & Unstable\\
        \noalign{\vskip 3pt}
        \hline\hline
    \end{tabular}
    \caption{Classification of two-qubit stabilizer codes with stabilizer $ZZ$ or $XY$. For each non-trivial fixed point that corresponds to a pure non-stabilizer state, we report the dimension of its local stable manifold. Only the protocol corresponding to the first row for $S=ZZ$ can distill magic states, which is the same as the protocol in Sec.~\ref{sec:repetition}.}
    \label{tab:two-qubit-families}
\end{table}

\section{Gate synthesis advantages of exotic magic states}
\label{sec:gate-synthesis}

The magic state distilled from the two-qubit code protocol can be consumed to implement the non-Clifford rotation $R_y(\theta_\star)$ through magic gate teleportation. Here, we study whether adding this rotation to the canonical Clifford+$T$ gate set reduces the number of non-Clifford gates needed to approximate single-qubit gates. The reason for retaining $T$ in the synthesis is that conventional MSD protocols for the $\ket{T}$ state achieve higher-order error suppression~\cite{BravyiKitaev2005, bravyi2012}, whereas our two-qubit protocol suppresses errors only linearly near its target. 

We therefore ask how much the synthesis cost can be reduced by supplementing Clifford+$T$ with exotic rotations. We consider the following three gate sets.
\begin{enumerate}

    \item Clifford+$T$ with the rotation $R_y(\theta_\star)$ from the proposed two-qubit protocol in Sec.~\ref{sec:repetition}.
    \item Clifford+$T$ with the rotation $R_y(\theta)$ from the three-qubit protocol~\cite{HowardDawkins2016}, where $\theta\approx 0.666$.

    \item Clifford+$T$ with both rotations, $R_y(\theta_\star)$ and $R_y(\theta)$.
\end{enumerate}

We assume all elementary gates in the gate set are ideal. We measure the error between a target unitary $U$ and a synthesized unitary $V$ by $\varepsilon(U,V)=\sqrt{1-\lvert\operatorname{Tr}(U^\dagger V)\rvert/2}$. For each fixed error tolerance $\varepsilon$, we randomly sample 500 single-qubit target gates. For each gate set, we search a precomputed set of gate sequences for the approximation with the fewest non-Clifford gates satisfying $\varepsilon(U,V)\leq\varepsilon$. Clifford gates are treated as free, and each non-Clifford rotation is counted. We average the counts over the targets and compare them with the published Clifford+$T$ baseline~\cite{kliuchnikov_practical_2016}. The simulation details can be found in Appendix~\ref{app:gate_synthesis}. Notably, we alternate Clifford and non-Clifford gates, following the circuit form used to define the $T$ count in~\cite{kliuchnikov_practical_2016}. To reduce the number of branches in the search, we allow only six choices of Clifford gates from $\{ X, Y, Z, H, S, S^\dagger \}$. Allowing all $24$ Cliffords may further reduce the non-Clifford gate counts for each of the three gate sets we considered. 

\begin{figure}[t]
    \centering
    \includegraphics[width=0.9\linewidth]{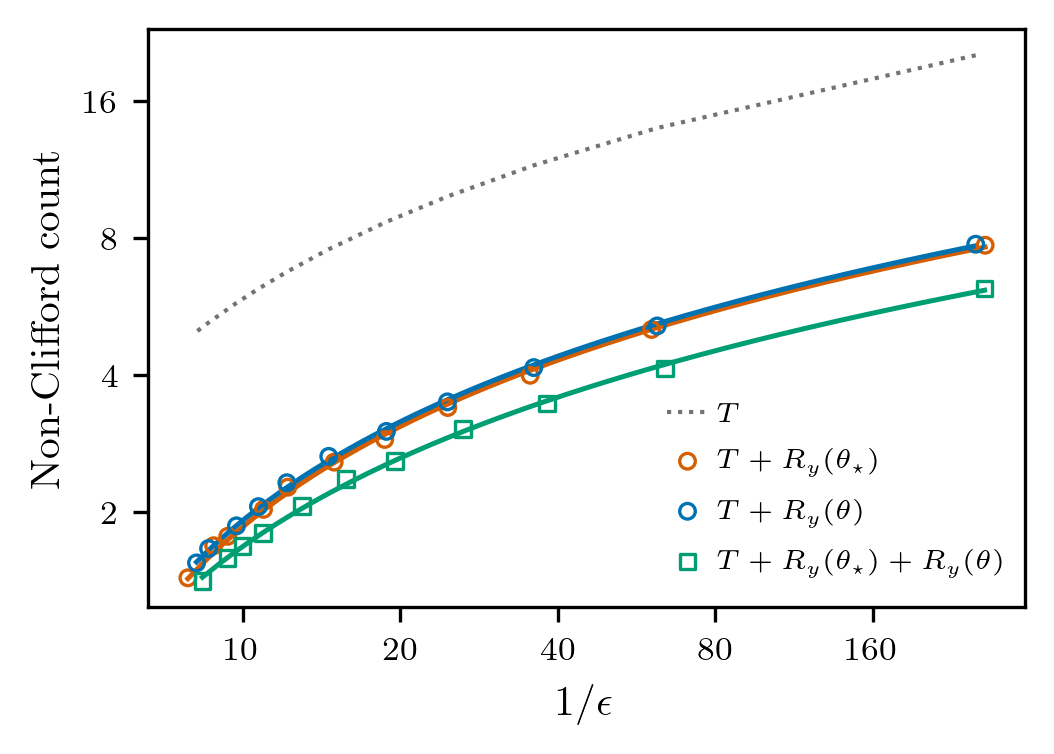}
    \caption{
    Average count of non-Clifford gates required to approximate single-qubit unitaries, as a function of the inverse error tolerance $1/\varepsilon$. The dashed curve is plotted based on the fit in~\cite {kliuchnikov_practical_2016}.}
    \label{fig:gate_synthesis}
\end{figure}

Fig.~\ref{fig:gate_synthesis} shows that adding $R_y(\theta_\star)$ reduces the average non-Clifford gate count at given error tolerances. For example, at $\varepsilon=0.05$, we need approximately nine non-Clifford gates on average for Clifford+$T$. However, we only need approximately three when $R_y(\theta_\star)$ is available. Adding the other non-Clifford rotation $R_y(\theta)$ alone gives similar savings. The gate set containing both rotations achieves an even lower average count. These results suggest that the magic states distilled from the two-qubit MSD protocol could be practically useful when high-fidelity $\ket{T}$ states are already available. 

\section{Logical-level performance with the Steane code}

Magic state distillation is typically performed on encoded logical qubits. To assess the practical performance of the two-qubit protocol, we study its performance on encoded logical qubits under circuit-level noise. We choose the $[\![7, 1, 3]\!]$ Steane code to encode each logical qubit, which admits transversal implementation of the full Clifford group. The simulation details are in Appendix~\ref{app:logical_level_performance}. 

\begin{figure}[t]
    \centering
    \includegraphics[width=\linewidth]{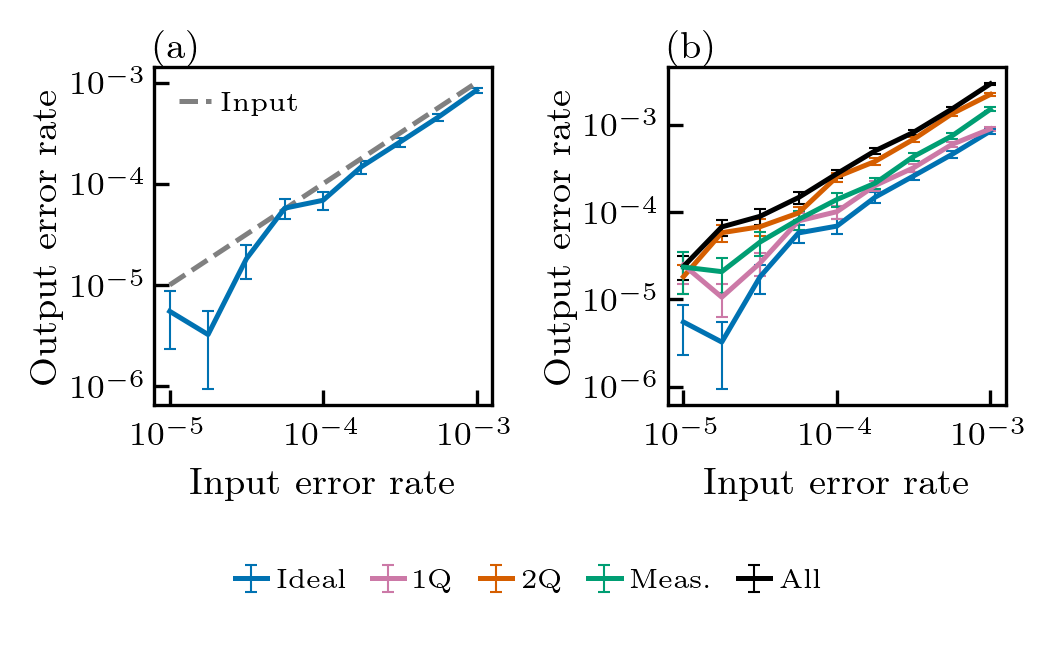}
    \caption{Circuit-level simulation for the two-qubit MSD protocol using the $[\![7, 1, 3]\!]$ Steane code and noisy inputs. Both panels show the effective output error $2(1-F_{\rm L})$ versus the input depolarizing-channel weight $s=2p_0$. (a) Distillation performance with ideal circuit operations. (b) Distillation performance under noisy circuit operations. The 1Q, 2Q, and Meas. curves correspond to simulations in which only the indicated component is noisy with depolarizing noise. The All curve includes the full circuit-level noise.}
    \label{fig:2Q_logical_plots}
\end{figure}

We first consider logical distillation with only input state error and ideal circuit operations. Depolarizing noise is applied independently to two copies of the physical magic state, and each noisy copy is then encoded using an ideal Steane encoding circuit, shown in Fig.~\ref{fig:steane_encoding}. One round of distillation is performed using ideal transversal Clifford gates and ideal measurements, post-selecting on the $+1$ outcome of the logical $Z$ operator. Notably, Fig.~\ref{fig:2Q_logical_plots} plots the output error as \(2(1-F_{\rm L})\), where \(F_{\rm L}\) is the fidelity of the logical output. This is because the input depolarizing parameter \(s\) equals twice the input infidelity, so doubling the output infidelity puts both axes on the same scale
Fig.~\ref{fig:2Q_logical_plots}(a) compares these input and output errors for one round.

We then consider the performance of the two-qubit MSD protocol under circuit-level noise. As shown in black in Fig.~\ref{fig:2Q_logical_plots}(b), circuit-level noise makes the output error rate worse than the ideal case. In particular, the output state has a larger error than the input error.
We also simulate the cases where only one kind of circuit component is noisy under depolarizing noise.
Specifically, we consider noise for the single-qubit gates (1Q), two-qubit gates (2Q), and measurements (Meas.) in Fig.~\ref{fig:2Q_logical_plots}(b). We conclude that the two-qubit gates are the leading noise source.

\section{Discussion}

We have shown that a pure magic state is distillable by a protocol based on a two-qubit repetition code. A stabilizer code with one physical qubit has a trivial stabilizer group and cannot distill a mixed input state. Therefore, our proposed two-qubit protocol uses the minimum number of identical single-qubit input states per round among qubit stabilizer-code distillation protocols. Up to Clifford equivalence, our protocol is the only two-to-one MSD protocol based on a qubit stabilizer code. 

The two-qubit MSD protocol can only distill into the target magic state using input states that lie on the stable manifold. For input states under depolarizing noise, we show that partial distillation is possible for a finite number of rounds. Furthermore, we numerically illustrated the advantage of using $R_y(\theta_\star)$ and $R_y(\theta)$ in reducing the non-Clifford costs of synthesizing single-qubit unitary gates. Finally, in circuit-level simulations of the protocol on Steane-encoded qubits, two-qubit gate noise had the largest contribution to the output error.

An open question is which exotic non-Clifford rotations are most useful for gate synthesis. In our numerical benchmarks, the rotations associated with the two- and three-qubit protocols give similar average non-Clifford gate counts when added individually to Clifford+$T$. A natural direction is to consider more exotic non-Clifford rotations and their role in reducing gate synthesis costs.

Another question is whether, given a pure target state, we can identify a stabilizer code for which repeated rounds converge to that state, and determine the smallest code that suffices. A useful design method would therefore identify both the states a code can distill and the input errors it can suppress.

\section*{Code availability}

The simulation and analysis code used in this study is available in the
\href{https://github.com/Sal7ySalt/Smallest-MSD-Protocol}{GitHub repository}.

\section*{Acknowledgement}
This research was sponsored by the NSF (QLCI, Award No. OMA-2120757) and the U.S. Army Research Office (ARO) under grant W911NF-23-1-0051.
The views and conclusions contained in this document are those of the authors and should not be interpreted as representing the official policies, either expressed or implied, of the ARO or the U.S. Government.

\clearpage
\appendix

\section{Mixed-state convergence on the one-dimensional stable manifold}
\label{app:repetition-purity}

For the two-qubit repetition code in Eq.~\ref{eq:2q_example}, we show that an input mixed state on the local stable manifold remains on the manifold after each round of distillation. As established in Sec.~\ref{sec:repetition}, the target fixed point $\mathbf r_\star$ has a one-dimensional local stable manifold with tangent direction $(1,0,1)$, parametrized near the fixed point by Eq.~\eqref{eq:repetition-stable-manifold}.

By the stable-manifold theorem, the distillation map in Eq.~\eqref{eq:repetition-map} maps points on the local stable manifold sufficiently close to $\mathbf r_\star$ back onto the same manifold. Thus, for sufficiently small $t$, we can write
\begin{gather}
    \Phi(\mathbf{r} (t)) = \mathbf{r} (g(t)) ,
\end{gather}
where $g(0) = 0$ and $g^\prime (0) = x_\star$.

Since $0 < x_\star < 1$, the map $g$ is locally contracting. Therefore, we can restrict the parametrization to a sufficiently small interval around $t=0$ such that $g$ maps into itself. Denoting the corresponding portion of the stable manifold by $W^s_{\mathrm{loc}}(\mathbf r_\star)$, we obtain
\begin{gather}
    \Phi \bigl( W^s_{\mathrm{loc}} (\mathbf{r}_\star) \bigr) \subseteq W^s_{\mathrm{loc}} (\mathbf{r}_\star) .
\end{gather}
Consequently, any initial state $\mathbf{r}_0 \in W^s_{\mathrm{loc}} (\mathbf{r}_\star)$ remains on the manifold after every round, satisfying
\begin{gather}
    \lim_{k \to \infty} \Phi^k(\mathbf{r}_0) = \mathbf{r}_\star .
\end{gather}
Moreover, the local expansion in Eq.~\eqref{eq:repetition-stable-manifold} gives
\begin{gather}
    |\mathbf{r}(t)|^2 = 1+2(x_\star + z_\star)t + \mathcal{O} (t^2),
\end{gather}
where sufficiently small negative values of $t$ correspond to mixed states on the stable manifold.

To verify that these states remain mixed after distillation, consider an input $\mathbf{r} = (x,0,z)$ with $x^2 + z^2 < 1$. Equation~\eqref{eq:repetition-map} gives
\begin{gather}
    1 - |\Phi(\mathbf{r})|^2 = \frac{ (1 - x^2 - z^2) (1 + x^2 - z^2)}{ (1 + z^2)^2 } > 0.
\end{gather}

Therefore, strictly mixed states on the local stable manifold remain strictly mixed and on the manifold after every finite number of successful distillation rounds. Asymptotically, they converge to the pure non-stabilizer target state $\mathbf{r}_\star$.

\section{Fixed points and convergence in two-qubit stabilizer reduction}
\label{app:two-qubit-classification}

Here, we analyze the two-qubit protocols listed in Tab.~\ref{tab:two-qubit-families}. We first show that mixed inputs cannot converge to either the $XY$ saddles with two-dimensional local stable manifolds or the non-hyperbolic $ZZ$ fixed points. We then enumerate the Clifford-inequivalent protocols and report the identified fixed points corresponding to pure non-stabilizer states, and their Jacobian spectra.

\subsection{Absence of mixed-state convergence for the two-dimensional stable manifold examples}
\label{app:two-dimensional-purity}

We now examine whether mixed input states can converge to the pure non-stabilizer target state for the protocols with two-dimensional local stable manifolds in Tab~\ref{tab:two-qubit-families}. Consider the stabilizer reduction specified by 
\begin{gather}
    S=XY ,  \qquad \overline X=YX , \qquad  \overline{Z} = IY ,
\end{gather}
whose stabilizer reduction map is 
\begin{gather}
    \Phi(\mathbf{r}) = \left( \frac{xy + z^2}{1+xy} \ , \ \frac{z(x - y)}{1 + xy} \ , \ \frac{x + y}{1 +xy} \right) .
\end{gather}
From the map, we obtain
\begin{gather} 
    1 - |\Phi (\mathbf{r}) |^2 = \frac{(1 + z^2) (1-|\mathbf{r} |^2) }{(1 + xy)^2}.
\end{gather}
Defining
\begin{gather}
    \delta_k = 1 - |\mathbf{r}_k|^2 , \qquad q(\mathbf{r}_k) = \frac{1 + z_k^2}{(1 + x_k y_k)^2},
\end{gather}
the evolution of the state satisfies $\delta_{k+1}=q(\mathbf r_k)\delta_k$. Suppose that a mixed input state $\mathbf{r}_0$ converges to the pure target fixed point $\mathbf{r}_\star$. Then,
\begin{gather}
    \lim_{k \to \infty} \delta_k = 0, \qquad \lim_{k \to \infty} q (\mathbf{r}_k) = q (\mathbf{r}_\star) \approx 1.17 > 1 .
\end{gather}
Consequently, there exists an integer $N$, such that
\begin{gather}
    q (\mathbf{r}_k) > 1, \qquad k \geq N.
\end{gather}
Since $\delta_0 > 0$ and $q (\mathbf{r}_k) > 0$ for every mixed state, it follows that
\begin{gather}
    \delta_{ k+1} > \delta_k > 0, \qquad k \geq N,
\end{gather}
contradicting $\delta_k \to 0$. 

Therefore, no mixed input state can converge to $\mathbf{r}_\star$ under repeated stabilizer reduction rounds. The same reasoning and conclusion hold for the protocol with $S=XY$, $\overline X=YZ$, and $\overline Z=IY$. 

\subsection{Absence of mixed-state convergence at the non-hyperbolic targets}
\label{app:nonhyperbolic-purity}

For the stabilizer generator $ZZ$ in Tab.~\ref{tab:two-qubit-families}, the logical Pauli operator choices $(A,C)$ and $(B,C)$ yield non-hyperbolic fixed points. Here, we show that mixed input states cannot converge to these fixed points.

For the assignment $(\overline X,\overline Z)=(A,C)$, the map is $\Phi=(f_A,f_B,f_C)$. Its pure non-stabilizer fixed points are $(\pm\varphi q,b,\pm q)$, with matching signs, where
\begin{equation}
    q=\sqrt{\sqrt5-2},\qquad
    \varphi=\frac{1+\sqrt5}{2},\qquad
    b=\frac{3-\sqrt5}{2}.
\end{equation}
The two targets are related by a Clifford rotation, so we consider $\mathbf{r}_\star=(\varphi q,b,q)$. The Jacobian eigenvalues are $1$ and $-1\pm i$. The eigenvector with eigenvalue $1$ is
\begin{equation}
    \mathbf v=(1,(\sqrt5-1)q,1),\qquad
    \mathbf r_\star\cdot\mathbf v=\frac52(\sqrt5-1)q>0.
\end{equation}
Any convergent orbit must eventually lie on a local center-stable manifold tangent to $\mathbf v$. Parametrizing this manifold by the purity defect $\delta=1-|\mathbf r|^2$ gives
\begin{equation}
    \mathbf r(\delta)=\mathbf r_\star-
    \frac{\delta}{5(\sqrt5-1)q}\mathbf v+\mathcal O(\delta^2).
\end{equation}
For every $ZZ$ logical assignment, the purity defect obeys
\begin{equation}
    \delta'=M(\mathbf r)\delta,\qquad
    M(\mathbf r)=\frac{1-z^2+x^2+y^2}{(1+z^2)^2}.
\end{equation}
Substitution of the local expansion yields
\begin{equation}
    \delta'=\delta+\frac{5+3\sqrt5}{40}\delta^2
    +\mathcal O(\delta^3).
\end{equation}
The quadratic coefficient is positive, so a sufficiently small positive purity defect increases on this manifold. This excludes convergence from mixed states. Moreover, $M>0$ throughout the open Bloch ball, so a mixed state cannot reach a pure target in a finite number of rounds.

The other non-hyperbolic assignment, $(B,C)$, has map $(f_B,-f_A,f_C)$. It is related to the preceding map by the reflection $(x,y,z)\mapsto(-y,-x,z)$, which preserves purity and transfers the same exclusion of mixed-state convergence.

\subsection{Enumeration of Clifford-inequivalent protocols}

For a fixed stabilizer generator $S$, we write the logical Pauli operators in terms of the representatives $A$, $B$, and $C$ from Sec.~\ref{sec:generalization}. Two operators that differ by multiplication by $S$ act identically on the accepted codespace. There are six ordered choices of distinct classes for $(\overline{X}, \overline{Z})$. Each pair has four sign choices, with $\overline{Y} = i \overline{X} \overline{Z}$ fixing the third Pauli operator. This gives 24 assignments for each generator. 

To identify equivalent assignments, we use the Clifford conjugation in Eq.~\eqref{eq:two-qubit-clifford-stabilizers}. We require the conjugation to preserve $S$, allowing an exchange of the two qubits because the input is $\rho^{\otimes 2}$. 

A single-qubit Clifford preserves $ZZ$ under conjugation if it sends $Z$ to $\pm Z$. The eight rotations of this form are generated by $(x,y,z) \mapsto (-y,x,z)$ and $(x,y,z) \mapsto (x,-y,-z)$. The first input substitution reverses the signs of $f_B$ and $f_C$. The second reverses the signs of $f_A$ and $f_C$. 

Similarly, a single-qubit Clifford that preserves $XY$ under Clifford conjugation will have four allowed rotations generated by $(x,y,z) \mapsto (-x,-y,z)$ and $(x,y,z) \mapsto (y,x,-z)$. The first input substitution reverses the signs of $g_A$ and $g_C$. The second leaves all three functions unchanged. 

Starting from each representative in Table~\ref{tab:two-qubit-families}, we apply the two generating rotations for its stabilizer until no further pairs are obtained. The resulting classes are listed in Table~\ref{tab:enumeration_inequivalent_protocols}. The signs $s, t \in \{+1, -1 \}$ are independent, and repeated occurrences of the same sign denote the same choice. The rows exhaust the 24 assignments in each family. For $ZZ$ and $XY$, there are five and eight inequivalent protocols, respectively. 

\begin{table}[t]
    \centering
    \setlength{\tabcolsep}{10pt}
    \begin{tabular}{c|c|r@{\hspace{0.3em},\hspace{0.3em}}l}
        \hline\hline
        \noalign{\vskip 3pt}
        $S$ & Representative & \multicolumn{2}{c}{Pairs in the class} \\
        \hline
        \multirow{5.9}{*}{$ZZ$}
            & $(A,B)$  & $(sA,tB)$   & $(sC,tB)$   \\
            & $(B,A)$  & $(sB,A)$    & $(sC,A)$    \\
            & $(A,C)$  & $(sA,C)$    & $(sB,-C)$   \\
            & $(B,C)$  & $(sB,C)$    & $(sA,-C)$   \\
            & $(B,-A)$ & $(sB,-A)$   & $(sC,-A)$   \\
        \hline
        \multirow{9}{*}{$XY$}
            & $(A,B)$   & $(A,B)$    & $(C,-B)$    \\
            & $(B,A)$   & $(sB,sA)$  & $(-C,sA)$   \\
            & $(A,C)$   & $(A,sC)$   & $(sB,sC)$   \\
            & $(C,A)$   & $(C,sA)$   & $(sB,-sA)$  \\
            & $(C,B)$   & $(C,B)$    & $(-A,-B)$   \\
            & $(-A,B)$  & $(-A,B)$   & $(-C,-B)$   \\
            & $(A,-B)$  & $(A,-B)$   & $(-C,B)$    \\
            & $(-A,-C)$ & $(-A,sC)$  & $(sB,-sC)$  \\
        \noalign{\vskip 3pt}
        \hline\hline
    \end{tabular}
    \caption{Clifford-equivalence classes of signed logical Pauli pairs $(\overline{X},\overline{Z})$ for $S=ZZ$ and $S=XY$. Each row lists one representative and all pairs equivalent to it under the conjugation in Eq.~\ref{eq:two-qubit-clifford-stabilizers}, allowing exchange of the two identical inputs. The 24 signed assignments form five classes for $ZZ$ and eight for $XY$.}
    \label{tab:enumeration_inequivalent_protocols}
\end{table}

\subsection{Pure non-stabilizer fixed points and local stability}

For each map $\Phi$ in Table~\ref{tab:two-qubit-families}, we search for solutions of $\Phi(\mathbf{r}) = \mathbf{r}$ using \texttt{scipy.optimize.root}~\cite{2020SciPy-NMeth}. We start the solver at $9^3$ points on a uniform Cartesian grid over $[-1,1]^3$. A finite candidate with a finite residual is retained if 
\begin{gather}
    \lVert \Phi (\mathbf{r}) - \mathbf{r} \rVert_2<10^{-8}, \qquad \bigl| \lVert \mathbf{r} \rVert_2 - 1 \bigr|<10^{-6}.
\end{gather}
We apply the purity test after root finding. Candidates within Euclidean distance $10^{-6}$ of an already retained point are counted only once. At the non-stabilizer fixed points, we evaluate the full Jacobian and compute its eigenvalues numerically. The results are summarized in Table~\ref{tab:pure-nonstabilizer-fixed-points}, which displays only the non-stabilizer fixed points and their corresponding Jacobian eigenvalues. 

The fixed points whose Jacobian eigenvalues all have modulus greater than one are repelling. For $S=XY$, the assignments $(B,A)$ and $(C,A)$ each have a saddle with a two-dimensional local stable manifold. Appendix~\ref{app:two-dimensional-purity} shows that no mixed input converges to either saddle. For $S=ZZ$, Appendix~\ref{app:nonhyperbolic-purity} excludes convergence from mixed inputs to the non-hyperbolic fixed points of the $(A,C)$ and $(B,C)$ maps. 

Among the non-stabilizer fixed points identified in Table~\ref{tab:pure-nonstabilizer-fixed-points}, only the repetition-code target of Sec.~\ref{sec:repetition} can be reached asymptotically from a mixed input.

\begin{table*}[ht]
    \centering
    \small
    \renewcommand{\arraystretch}{1.12}
    \begin{tabular*}{\textwidth}{@{\extracolsep{\fill}}c c l l @{}}
        \hline\hline
        $S$ & $(\overline X,\overline Z)$ & Fixed point $\mathbf{r}_\star$ & Eigenvalue moduli of $J_\star$ \\
        \hline
        $ZZ$ & $(A,B)$
             & $(0.83929,0,0.54369)$
             & $0.83929,\, 1.29560,\, 1.29560$ \\
             & & $(-0.54369,\pm0.78551,-0.29560)$
             & $1.54369,\,1.75709,\, 1.75709$ \\
             & $(B,A)$ & --- & --- \\
             & $(A,C)$ & $(\pm0.78615,0.38197,\pm0.48587)$
             & $1,\, 1.41421 ,\, 1.41421$ \\
             & $(B,C)$ & $(-0.38197,\mp0.78615,\pm0.48587)$
             & $1,\, 1.41421,\, 1.41421$ \\
             & $(B,-A)$ & $(-1/2, \pm 0.86603,0)$
             & $2,\,-2,\,-2$ \\
        \hline
        $XY$ & $(A,B)$ & --- & --- \\
             & $(B,A)$ & $(0.61727,0.24328,0.74819)$
             & $1.17908,\, 0.97573,\, 0.97573$ \\
             & & $(0.24328,-0.74819,-0.61727)$
             & $2.06403,\, 1.61497,\, 1.61497$ \\
             & & $(-0.74819,0.61727,-0.24328)$
             & $3.65716,\, 2.61657,\, 2.61657$ \\
             & $(A,C)$ & --- & --- \\
             & $(C,A)$ & $(0.24328,0.61727,0.74819)$
             & $1.17908,\, 0.97573,\, 0.97573$ \\
             & & $(-0.74819,0.24328,-0.61727)$
             & $2.06403,\, 1.61497,\, 1.61497$ \\
             & & $(0.61727,-0.74819,-0.24328)$
             & $3.65716,\, 2.61657,\, 2.61657$ \\
             & $(C,B)$ & $(\pm0.78615,\mp0.48587,-0.38197)$
             & $3,\, 2.23607,\, 2.23607$ \\
             & $(-A,B)$ & $(\pm 0.48587,\mp 0.78615,-0.38197)$
             & $3,\, 2.23607,\, 2.23607$ \\
             & $(A,-B)$ & --- & --- \\
             & $(-A,-C)$ & $(-0.54369,0.83929,0)$
             & $3.38298,\, 2.54369,\, 2.54369$ \\
             & & $(0.29560,-0.54369,\pm0.78551)$
             & $2.29560,\, 1.65889,\, 1.65889$ \\
        \hline\hline
    \end{tabular*}
    \caption{Pure non-stabilizer fixed points and Jacobian spectra for the representatives in Table~\ref{tab:two-qubit-families}. Decimal entries are rounded to five places.}
    \label{tab:pure-nonstabilizer-fixed-points}
\end{table*}

\section{Simulation details}

\subsection{Gate synthesis}
\label{app:gate_synthesis}

For each gate set in Sec.~\ref{sec:gate-synthesis}, we build a database of single-qubit unitaries by iteratively left-multiplying stored entries by Clifford and non-Clifford gates in alternating order.

The elementary Clifford gates used in the expansion are $X$, $Y$, $Z$, $H$, $S$, and $S^\dagger$. Each $T$, $R_y(\theta_\star)$, or $R_y(\theta)$ rotation contributes one to the non-Clifford count, and Clifford gates contribute zero. We identify unitaries up to global phase and store their Pauli-basis coefficients, non-Clifford counts, the parent indices, and gate labels needed to reconstruct the corresponding circuits. We cap the search at 10 non-Clifford gates for sets 1 and 2 and at 8 for set 3 because the number of reachable unitaries generated grows rapidly with the maximum non-Clifford gate count allowed. 

We generate 500 single-qubit targets with Qiskit's \texttt{random\_unitary}~\cite{javadi-abhariQuantumComputingQiskit2024} function. For each target $U$ and tolerance $\varepsilon$, we retrieve candidate unitaries within Euclidean distance $\sqrt{2} \,\varepsilon$ of the target's four-component $\mathrm{SU} (2)$ key using scikit-learn's \texttt{NearestNeighbors.radius\_neighbors}~\cite{JMLR:v12:pedregosa11a} function. Among the candidates satisfying $\varepsilon (U,V) \leq \varepsilon$, we select the one with the fewest non-Clifford gates. At each of the nine tolerances in the range $0.006 \leq \varepsilon \leq 0.2$, every target has at least one qualifying entry in each database. Figure~\ref{fig:gate_synthesis} reports the average of the minimum non-Clifford counts found for the 500 targets.

\subsection{Logical-level performance}
\label{app:logical_level_performance}

\begin{figure}[ht]
\centering
\begin{tikzpicture}[
    scale=0.75,
    qubit/.style={
        circle,
        draw,
        thick,
        fill=white,
        minimum size=5mm,
        inner sep=0pt,
        font=\small
    }
]

\definecolor{ccred}{RGB}{220,68,55}
\definecolor{ccgreen}{RGB}{15,157,88}
\definecolor{ccblue}{RGB}{66,133,244}

\coordinate (q0) at (0,3);
\coordinate (q1) at (-1.5,1);
\coordinate (q3) at (1.5,1);
\coordinate (q4) at (-3,-1);
\coordinate (q6) at (3,-1);
\coordinate (q5) at (0,-1);
\coordinate (q2) at (0,0.5);

\fill[ccred!30]   (q0) -- (q1) -- (q2) -- (q3) -- cycle;
\fill[ccgreen!30] (q1) -- (q4) -- (q5) -- (q2) -- cycle;
\fill[ccblue!30]  (q3) -- (q2) -- (q5) -- (q6) -- cycle;

\draw[ccred, thick]   (q0) -- (q1) -- (q2) -- (q3) -- cycle;
\draw[ccgreen, thick] (q1) -- (q4) -- (q5) -- (q2) -- cycle;
\draw[ccblue, thick]  (q3) -- (q2) -- (q5) -- (q6) -- cycle;

\draw[thick] (q0)--(q1)--(q4);
\draw[thick] (q0)--(q3)--(q6);
\draw[thick] (q4)--(q5)--(q6);
\draw[thick] (q1)--(q2)--(q3);
\draw[thick] (q2)--(q5);

\node[qubit] at (q0) {$q_0$};
\node[qubit] at (q1) {$q_1$};
\node[qubit] at (q2) {$q_2$};
\node[qubit] at (q3) {$q_3$};
\node[qubit] at (q4) {$q_4$};
\node[qubit] at (q5) {$q_5$};
\node[qubit] at (q6) {$q_6$};

\end{tikzpicture}
\caption{Steane code represented as a seven-qubit color code. Each face represents the support of $X$- and $Z$-type stabilizers.}
\label{fig:steane_code}
\end{figure}
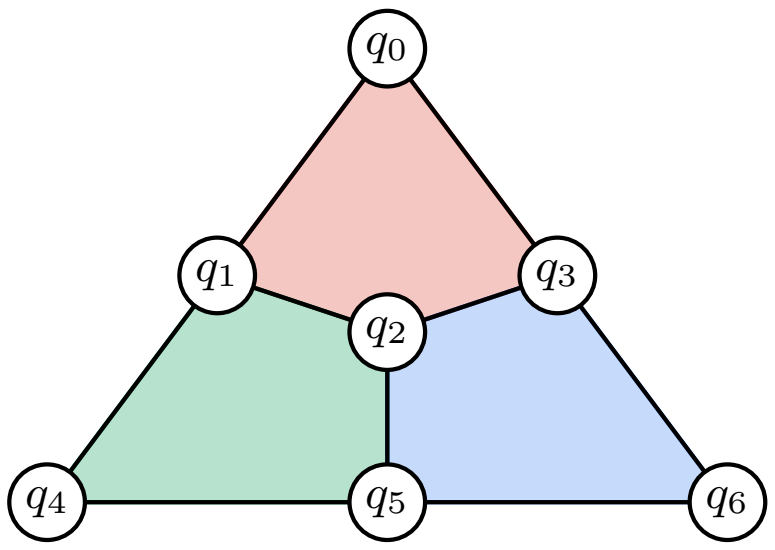

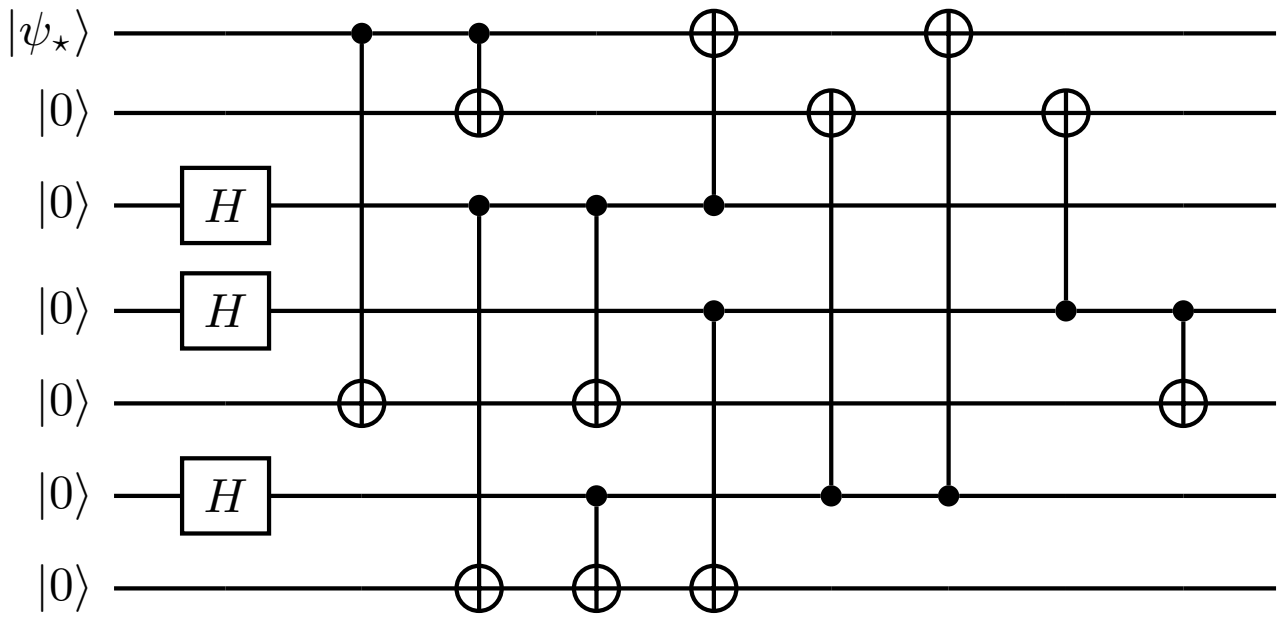
\begin{figure}[ht]
    \centering
    \begin{quantikz}[column sep=0.45cm, row sep=0.20cm]
        \lstick{$|\psi_\star \rangle$} & \qw & \ctrl{4} & \ctrl{1} & \qw & \targ{} & \qw & \targ{} & \qw & \qw & \qw \\
        \lstick{$|0\rangle$} & \qw & \qw & \targ{} & \qw & \qw & \targ{} & \qw & \targ{} & \qw & \qw \\
        \lstick{$|0\rangle$} & \gate{H} & \qw & \ctrl{4} & \ctrl{2} & \ctrl{-2} & \qw & \qw & \qw & \qw & \qw \\
        \lstick{$|0\rangle$} & \gate{H} & \qw & \qw & \qw & \ctrl{3} & \qw & \qw & \ctrl{-2} & \ctrl{1} & \qw \\
        \lstick{$|0\rangle$} & \qw & \targ{} & \qw   & \targ{} & \qw & \qw & \qw & \qw & \targ{}  & \qw \\
        \lstick{$|0\rangle$} & \gate{H} & \qw & \qw & \ctrl{1} & \qw & \ctrl{-4} & \ctrl{-5} & \qw & \qw & \qw \\
        \lstick{$|0\rangle$} & \qw & \qw & \targ{} & \targ{} & \targ{} & \qw & \qw & \qw & \qw & \qw 
    \end{quantikz} 
    \caption{Encoding circuit for the $[\![7, 1, 3]\!]$ Steane code. The wires are labeled $q_0, \ldots , q_6$ from top to bottom. The circuit maps $|\psi_\star \rangle|0\rangle^{\otimes 6}$ to the encoded logical state $|\psi_\star \rangle_L$.}
    \label{fig:steane_encoding}
\end{figure}

We simulate one round of the two-qubit distillation circuit in Fig.~\ref{fig:2MSD}, with each wire encoded in a $[\![7, 1, 3]\!]$ Steane block, shown in Fig.~\ref{fig:steane_code}. To prepare each logical input state, we initialize $q_0$ by $R_y(\theta_\star) |0\rangle = |\psi_*\rangle$, followed by an independent single-qubit depolarizing channel of weight $s$ as in Eq.~\eqref{eq:repetition-noise}. With the other six qubits initialized in $|0\rangle$, we can achieve the logical encoding using the circuit in Fig.~\ref{fig:steane_encoding}.

In Fig.~\ref{fig:steane_code}, each colored face supports one $X$-type and one $Z$-type stabilizer generator,
\begin{align}
    S^X_1 &= X_0X_1X_2X_3, &
    S^Z_1 &= Z_0Z_1Z_2Z_3, \notag \\
    S^X_2 &= X_1X_2X_4X_5, &
    S^Z_2 &= Z_1Z_2Z_4Z_5, \notag \\
    S^X_3 &= X_2X_3X_5X_6, &
    S^Z_3 &= Z_2Z_3Z_5Z_6.
    \label{eq:steane_stabilizers}
\end{align}
We use the logical Pauli representatives
\begin{align}
    \bar{X} = X_0X_1X_4,
    \qquad
    \bar{Z} = Z_0Z_1Z_4.
\end{align}

A logical CNOT in Fig.~\ref{fig:2MSD} is implemented by applying physical CNOTs between corresponding qubits in the two blocks. Applying a logical $H$ corresponds to physical $H$ gates on all seven qubits in the code block. Following the distillation circuit, we then measure all qubits of the second block in the $Z$ basis. A shot is retained when the parities of $\overline{Z}$ and all three $Z$-type stabilizers of the measured block are $+1$. Finally, we perform an ideal round of Steane syndrome extraction and recovery on the first block. We calculate the fidelity of the recovered state with the target state $|\psi_\star \rangle_L$ for each accepted shot and average these fidelities to obtain $F_{\rm L}$. Figure~\ref{fig:2Q_logical_plots} reports $2(1-F_{\rm L})$.

Each data point in Fig.~\ref{fig:2Q_logical_plots} uses input-state depolarization weight $s$ on both inputs, as defined in
Eq.~\eqref{eq:repetition-noise}. For the Ideal curve, this is the only noise source. For the 1Q, 2Q, and Meas.\ curves, we use the same sweep of $s$ and, at each point, set the error parameter of the corresponding circuit operation to that same value. Specifically, $s$ is the depolarizing parameter of each physical Hadamard (1Q) or CNOT (2Q), including those in the encoding circuit, and the bit-flip probability of each physical readout on the measured block (Meas.). We pass $s$ directly to Qiskit Aer’s \texttt{depolarizing\_error}~\cite{javadi-abhariQuantumComputingQiskit2024}, where it is the weight of the maximally mixed component, as in Eq.~\eqref{eq:repetition-noise}. The corresponding probabilities of a non-identity Pauli error are $3s/4$ for a Hadamard and $15s/16$ for a CNOT. The All curve combines the three circuit noise models.

\newpage

\bibliography{ref}

\end{document}